\documentclass[aps,prl,twocolumn,superscriptaddress,nofootinbib,floatfix]{revtex4-2}
\usepackage{amsmath,amssymb,graphicx,circuitikz}
\usepackage[colorlinks=true,linkcolor=blue,citecolor=blue,urlcolor=blue]{hyperref}
\usepackage[normalem]{ulem}
\graphicspath{{figures/}}
\newcommand{\av}[1]{\langle #1\rangle}
\newcommand{\dd}{\,\mathrm d}

\begin{document}
\title{Sum Rules and Bounds on the Reflection by Linear Time-Varying Loads}
\author{Amir Shlivinski}
\affiliation{School of Electrical and Computer Engineering, Ben-Gurion University of the Negev, Beer Sheva, Israel}
\author{Yakir Hadad}
\affiliation{School of Electrical Engineering, Tel Aviv University, Tel Aviv 69978, Israel}
\date{7 December 2026}
\begin{abstract}
Time modulation enables performance beyond classical bounds, such as the Bode–Fano and Rozanov bounds, by relaxing their underlying assumptions and opening an infinite-dimensional space of additional design degrees of freedom. But what fundamental bounds govern this temporal design space? Using Zadeh's system function, we address this question for a transmission line terminated by a parallel RC load or its dual, a series RL load, with a time-modulated reactive element. We derive three distinct bounds: a time-dependent bound on reflection at a fixed observation time, valid for arbitrary admissible modulation, and two time-independent bounds on carrier and total reflection under periodic modulation. Remarkably, the universal bounds in the periodic case depend on the modulation waveform only through the harmonic mean of the modulated element. The corresponding static sum rule bounds the total reflection integral from above and the carrier integral from below. The minimum of the modulated element further limits how far the carrier can exceed this static value. Thus, our results shed light on what can and cannot be achieved by time-modulation, and demonstrate that despite the infinite-dimensional freedom offered by time modulation, for the class of periodic modulations, fundamental limits on reflection control can be established using very little information about the modulation waveform.
\end{abstract}
\maketitle

\begin{figure}[t]
\centering\includegraphics[width=\columnwidth]{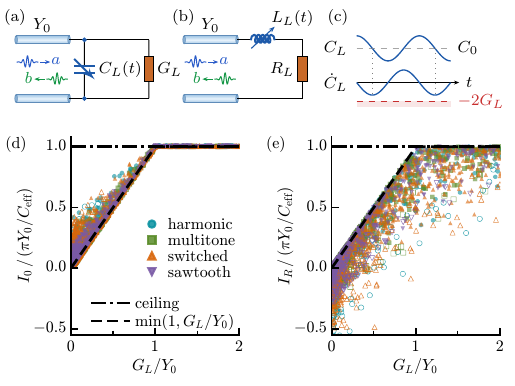}
\caption{Setup and bounds. A line of admittance $Y_0$ terminates in (a) a parallel $G_L$--$C_L(t)$ load or (b) its series $R_L$--$L_L(t)$ dual; $a$ and $b$ are the incident and reflected waves. (c) Periodic $C_L(t)$ and its rate of change. For absolutely continuous modulation, $\dot C_L\ge-2G_L$ almost everywhere excludes gain; violation permits but does not imply gain. Stability is guaranteed in either case. (d,e) Monte Carlo demonstration of Eq.~\eqref{eq:IR} for the parallel load: carrier integral $I_0$ and total-reflection integral $I_R$, respectively. Open symbols denote gain at some frequency. Dash-dotted: ceiling of $I_0$; dashed: static reference separating $I_0$ and $I_R$.}
\label{fig:circuit}
\end{figure}

\emph{Introduction.}---By revoking the assumption of time 
invariance{~\cite{sh18,caloz20b}}, it is possible to go beyond established 
performance bounds, such as the Bode--Fano 
(BF)~\cite{bode,fano} and Rozanov bounds \cite{rozanov}. Originally 
demonstrated using modulation synchronized with an incident 
signal~\cite{sh18,yang,olguin}, this concept has been 
extended to prescribed periodic modulation for enhancing 
antenna matching~\cite{lma,mekawy,arora} and wave 
absorption~\cite{firestein22,hayran}. The underlying idea is that time 
modulation relaxes the time-invariance and passivity assumptions of classical bounds 
and opens an infinite-dimensional space of additional 
design degrees of freedom: the modulation waveforms, 
whether periodic or aperiodic, smooth or abrupt.

A natural question then arises: \emph{can fundamental performance bounds be established over the space of temporal degrees of freedom?}   {Related bounds have been pursued along two lines: extensions of classical network theorems and matching to time-modulated networks~\cite{sounas,sounas23,sounas23b,olguin}, and time-domain bounds for time-\emph{invariant} systems as benchmarks for time-varying devices~\cite{stumpf24tap,stumpf24spl}. \emph{The classical sum rules}, however, must be reconsidered~\cite{monticone}, since a modulated load converts frequencies.} An incident tone returns at its own frequency, the \emph{carrier}, and at \emph{sidebands} shifted by multiples of the modulation frequency. The carrier reflection and the \emph{total reflection}, which adds the power in all sidebands, are then different quantities{~\cite{wang21}, and in a \emph{pumped network neither follows from the carrier transmission}, in which e.g., the BF or Rozanov type integrals of Ref.~\cite{bode,fano,rozanov} is written}.

Here, we answer the aforementioned question affirmatively for two 
of the simplest time-modulated loads: a parallel 
$G_L$--$C_L(t)$ circuit and its dual, a series 
$R_L$--$L_L(t)$ circuit, terminating a transmission 
line [Figs.~\ref{fig:circuit}(a) and 
\ref{fig:circuit}(b)]. For modulation prescribed 
independently of the incident signal, we establish 
three distinct sum rules and bounds governing reflection 
at a fixed observation time, at the carrier frequency, 
and across all sidebands. Remarkably, for periodic 
modulation, the principal bounds depend on the waveform 
only through the harmonic mean of the modulated element, while 
its minimum value  {limits how far the carrier integral can exceed that of the static load}.  These bounds are tested in a Monte Carlo simulation with thousands of randomly generated modulation waveforms [Figs.~\ref{fig:circuit}(d) and \ref{fig:circuit}(e)].

\emph{Approach and main result}.\textemdash We build on Zadeh's system function~\cite{zadeh},
whereby an incident tone $a(t)=e^{j\omega t}$ is reflected as
$b(t)=\Gamma(\omega;t)e^{j\omega t}${, the form also used for time-modulated reflectors~\cite{wang21}}.
Generalizing the classical BF integral to a fixed observation
time, we define
\begin{equation}
I(t)=\int_0^\infty\ln(1/|\Gamma(\omega;t)|)\dd\omega.
\label{eq:It}
\end{equation}
Our first key result is the temporal sum rule and bound
\begin{equation}
I(t)\!=\!\frac{\pi}{2}\rho(t)\!-\!\pi s_0(t)
\le\frac{\pi}{2}\rho(t),
\label{eq:one}
\end{equation}
where $\rho(t)=2Y_0/C_L(t)$ [$\rho(t)=2Z_0/L_L(t)$]
for the circuit in Fig.~\ref{fig:circuit}(a)
[Fig.~\ref{fig:circuit}(b)], and $s_0(t)\ge0$ is the
depth of a zero of $\Gamma(\omega;t)$ in the lower half
of the complex frequency plane~\cite[Sec.~S1]{sm}.
{The upper bound $(\pi/2)\rho(t)$, attained when $\Gamma(\omega;t)$ has no such zero, is referred to below as the \emph{ceiling}; it is independent of the load resistance}.
For periodic modulation, Eq.~(\ref{eq:one}) yields a sum
rule for carrier reflection and a bound on total reflection (see Eqs.~(\ref{eq:I0}) and (\ref{eq:IR}), respectively),
constraining what can be achieved by temporal modulation
irrespective of the choice of waveform or modulation frequency.

\emph{Layout and formulation.}---The system is a line of real admittance $Y_0$ ending in one of the two loads, Fig.~\ref{fig:circuit}: a conductance $G_L$ in parallel with a capacitor $C_L(t)$, or a resistor $R_L$ in series with an inductor $L_L(t)$. All element values are strictly positive \emph{at all times}. The line and the resistor are time-independent, and the reactive element does not depend on the signal; it is bounded above and away from zero, and its reciprocal has uniformly bounded total variation on intervals of unit length; jumps are allowed, with values taken just after a jump. With the waves normalized to power, the voltage and the current at the load are $v=(a+b)/\sqrt{Y_0}$ and $i=\sqrt{Y_0}\,(a-b)$, and $|a|^2$ is the incident power. The state $\psi(t)$ of the circuit is the capacitor's charge $q=C_Lv$ in the parallel load, or the inductor's flux $\phi=L_Li$ in the series load; either stays continuous in the case of discontinuity in $C_L(t)$ or $L_L(t)$. Kirchhoff's laws, $i=G_Lv+\dot q$ and $v=R_Li+\dot\phi$ respectively, then lead to one form,
\begin{equation}
 \dot\psi=A(t)\,\psi+B\,a,\qquad b=D\,a+F(t)\,\psi ,
 \label{eq:ss}
\end{equation}
with $A=-(Y_0+G_L)/C_L(t)$, $B=2\sqrt{Y_0}$, $F=\sqrt{Y_0}/C_L(t)$ and $D=-1$ for the parallel load, and $A=-(Z_0+R_L)/L_L(t)$, $B=2\sqrt{Z_0}$, $F=-\sqrt{Z_0}/L_L(t)$ and $D=+1$ for the series load. The loads are exact duals~\cite{desoer}, hence for brevity the results below are written for the parallel one. Equation~\eqref{eq:ss} is the state form of the time-varying circuit. All circuit elements are assumed ideal. The time-varying reactive elements store energy and exchange energy with the source that drives the modulation, the pump. Thus, the load does not conserve the power of the incoming signal $a(t)$. In this one-state load, $A(t)<0$ at all times, ensuring no parametric instability can occur.

For the incident tone $a=e^{j\omega t}$, Eq.~\eqref{eq:ss} gives the reflection function explicitly. With the decay rate $\lambda(t)=-A(t)>0$ and the port coefficient of Eq.~\eqref{eq:one}, which in the state form is $\rho(t)=-F(t)B/D$, it reads
\begin{equation}
 \Gamma(\omega;t)=D\Big[1-\rho(t)\int_0^\infty e^{-j\omega u-\Lambda_t(u)}\dd u\Big] ,
 \label{eq:closed}
\end{equation}
with $\Lambda_t(u)=\int_{t-u}^{t}\lambda(t')\dd t'$. Here $e^{-\Lambda_t(u)}$ is the causal impulse response of the load: the fraction of the charge delivered at the time $t-u$ that is still on the capacitor at the time $t$, so $\Gamma(\omega;t)$ contains the whole modulation's history and is not the instantaneous reflection of the circuit frozen at~$t$.

\emph{The sum rule at a fixed observation time.}--- Eq.~\eqref{eq:one} holds at every observation time and for every modulation that meets the conditions stated above. It rests on three properties of the reflection function in Eq.~\eqref{eq:closed}~\cite[Sec.~S1]{sm}. Since the integral in Eq.~\eqref{eq:closed} converges for $\operatorname{Im}\omega\le0$, $\Gamma(\omega;t)$ is analytic and bounded in the lower half of the complex frequency plane. Throughout that half plane its behavior at high frequency is
\begin{equation}
 \Gamma(\omega;t)=D\left[1-\frac{\rho(t)}{j\omega}\right]+O(\omega^{-2}) ,
 \label{eq:hf}
\end{equation}
and for switched elements as well~\cite[Sec.~S1]{sm}. The leading correction contains only the line and the modulated element, at its value at the observation time; the resistor is absent because at high frequency the capacitor shunts the conductance. Finally, $\Gamma(\omega;t)$ vanishes at a complex frequency $\omega$ only if the integral in Eq.~\eqref{eq:closed} takes there the value $1/\rho(t)$, which is real and positive. Because the weight $e^{-\Lambda_t(u)}$ is positive and decreases with $u$, the integral is real only on the imaginary axis of the $\omega$ plane, $\omega=-js$ with real $s$, where it falls monotonically as $s$ grows. Hence $\Gamma(\omega;t)$ has at most one zero in the lower half plane, and it lies on the imaginary axis, at $\omega=-js_0(t)$ with $s_0(t)>0$. It exists if and only if $\Gamma(0;t)$ and $D$ have opposite signs, and $s_0=0$ otherwise \cite[Sec.~S1]{sm}.

Equation~(\ref{eq:one}) then follows by the classical contour argument~\cite{bode,fano} (see also Ref.~\cite[Sec.~S1]{sm}). The reflection function is divided by the factor $(\omega+js_0)/(\omega-js_0)$, which has unit modulus on the real axis, and the logarithm of the quotient is integrated along the real axis and a large half circle below it. On the half circle only the term of order $1/\omega$ contributes, $\rho(t)$ from Eq.~\eqref{eq:hf} and $-2s_0(t)$ from the removed factor, and since $|\Gamma|$ is even in the frequency this gives Eq.~\eqref{eq:one}. A zero at the origin yields an integrable logarithmic singularity and contributes no zero-depth correction. The ceiling is thus local in time, whereas the zero depends on the whole history of the modulation.

\emph{Periodic modulation: the carrier and the total reflection.}---If the modulation has the period $T=2\pi/\Omega$, the reflection function $\Gamma(\omega;t)=\sum_n\gamma_n(\omega)e^{jn\Omega t}$ is periodic in $t$, and a unit tone at $\omega$ returns at $\omega+n\Omega$ with the amplitudes $\gamma_n$. Two measures can be defined as means over a period of the observation time:
\begin{equation}
\gamma_0(\omega)\!=\!\av{\Gamma(\omega;t)},\hspace{2mm} R(\omega)\!=\!\av{|\Gamma(\omega;t)|^2}\!=\!\sum_n|\gamma_n(\omega)|^2 .
 \label{eq:two}
\end{equation}
Here $\gamma_0(\omega)$ is what a receiver tuned to the excitation frequency reads, whereas $R(\omega)$ denotes the total reflected power (carrier and sidebands) per unit incident power. For a static load $R=|\gamma_0(\omega)|^2=|\Gamma(\omega)|^2$. 

Now, define
\begin{equation}
 I_0=\int_0^\infty\ln\frac{1}{|\gamma_0(\omega)|}\dd\omega,\mbox{ }
I_R=\int_0^\infty\frac12\ln\frac{1}{R(\omega)}\dd\omega .
 \label{eq:ints}
\end{equation}
Note that the spectra of the periodic load are the carrier $\gamma_0(\omega)$ and the total reflection $R(\omega)$ of Eq.~\eqref{eq:two}, which are means over the period $T$, so the integrals in Eq.~(\ref{eq:ints}) take the mean first and the logarithm afterward.
Then, using Eqs.~(\ref{eq:hf}) and (\ref{eq:two}) for the carrier, this interchange leaves the ceiling untouched \cite[Sec.~S1]{sm},
\begin{equation}
 I_0=\frac{\pi}{2}\av{\rho}-\pi s_g,\qquad s_g=0\ \ \text{for}\ \ G_L\ge Y_0 ,
 \label{eq:I0}
\end{equation}
where $s_g$ is the depth of the single lower-half-plane zero of $\gamma_0(\omega)$ (zero if absent){, and $(\pi/2)\av{\rho}$ is the ceiling of the carrier integral}. Equation~\eqref{eq:I0} follows as Eq.~\eqref{eq:one} did, because the mean of Eq.~\eqref{eq:closed} over the period keeps the three properties~\cite[Sec.~S1]{sm}. Whether $s_g$ exists is decided at $\omega\!\to\!0$, where the carrier is that of the conductance alone, $\gamma_0(0)=(Y_0-G_L)/(Y_0+G_L)$ for every periodic modulation; a zero strictly below the real axis exists if and only if $G_L<Y_0$~\cite[Sec.~S1]{sm}.
From the bounds on the carrier zero and the determinant argument in Appendix~A (see also Ref.~\cite[Secs.~S1 and S2]{sm}), we find
\begin{equation}
I_R\le\frac{\pi\min(Y_0,G_L)}{C_{\rm eff}}\le I_0\le\frac{\pi Y_0}{C_{\rm eff}} .
\label{eq:IR}
\end{equation}
Here $C_{\rm eff}=1/\av{1/C_L}$ is the harmonic mean of $C_L$ over the period,  {so that $\av{\rho}=2Y_0/C_{\rm eff}$, with $C_{\rm eff}\le\av{C_L}$}. The upper bound on $I_0$ follows from $s_g\ge0$ in Eq.~\eqref{eq:I0}, while the lower bound follows from  {$s_g\le\max(Y_0-G_L,0)/C_{\rm eff}$}, i.e., the carrier zero is never deeper than that of the static capacitor $C_{\rm eff}$~\cite[Sec.~S1]{sm}.
For $G_L\ge Y_0$ the bound on $I_R$ follows from the concavity of the logarithm, $\ln\av{|\Gamma|^2}\ge\av{\ln|\Gamma|^2}$, which gives $I_R\le\av{I(t)}\le\pi Y_0/C_{\rm eff}$.
For $G_L<Y_0$ the concavity argument is not enough, because $\av{I(t)}$ can
exceed $\pi G_L/C_{\rm eff}$, and the bound on $I_R$ is obtained from all the
sidebands together (see App. A). 
In the absence of time-modulation $I(t)=I_0=I_R=\pi\min(Y_0,G_L)/C_L\le\pi G_L/C_L$, which is the load's classical BF bound \cite{bode,fano}.  

Under modulation the three integrals (Eqs.~(\ref{eq:It}) and (\ref{eq:ints})) differ, and the modulation enters the ceiling of Eq.~\eqref{eq:I0} and the bounds of Eq.~\eqref{eq:IR} only through $C_{\rm eff}$. A static capacitor $C_{\rm eff}$ has the integral $\pi\min(Y_0,G_L)/C_{\rm eff}$, the static reference in Eq.~\eqref{eq:IR}. Hence this capacitor separates the two measures: $I_R$ cannot exceed its integral and $I_0$ cannot fall below it, for any waveform and any pump frequency [Figs.~\ref{fig:circuit}(d) and \ref{fig:circuit}(e)]. For $G_L\ge Y_0$ this integral is the ceiling $\pi Y_0/C_{\rm eff}$: the carrier reaches it, the total does not exceed it, and the resistor does not appear. For $G_L<Y_0$ it is the BF constant $\pi G_L/C_{\rm eff}$ of the static load $C_{\rm eff}$, so the resistor enters, and the carrier exceeds it for every nonconstant periodic modulation (up to changes on sets of measure zero), by the amount $\pi[(Y_0-G_L)/C_{\rm eff}-s_g]$ that the zero leaves.

The universal bounds in Eq.~\eqref{eq:IR} can be refined when the minimum capacitance $C_{\min}$ over the period is specified. For $G_L<Y_0$, the enhancement of the carrier integral over its static counterpart satisfies
\begin{equation}
 I_0-\frac{\pi G_L}{C_{\rm eff}}\le\pi(Y_0+G_L)
 \left(\frac{1}{C_{\min}}-\frac{1}{C_{\rm eff}}\right),
 \label{eq:depth_bound}
\end{equation}
as follows from a lower bound on the carrier zero depth~\cite[Sec.~S1]{sm}. Together with Eq.~\eqref{eq:IR}, this limits the enhancement both by the universal ceiling and by the available modulation excursion. In particular, the enhancement vanishes as $C_{\min}/C_{\rm eff}\to1$ (at fixed $C_{\rm eff}$).

The series load in Fig.~\ref{fig:circuit}(b) is dual to the parallel RC. Consequently, $\Gamma(\omega,t)$ is similar to that of the parallel load with the opposite sign, and Eqs.~\eqref{eq:one}, \eqref{eq:I0}, \eqref{eq:IR} and \eqref{eq:depth_bound} hold with $Y_0\to Z_0$, $G_L\to R_L$ and $C_L\to L_L$ (including the corresponding effective and minimum inductances), with the BF bound $\pi R_L/L_L$ in the static case.

\emph{Bandwidth.}--- {Because the integrals of Eqs.~\eqref{eq:It} and \eqref{eq:ints} extend over all frequencies, a band in which the reflection is held low contributes to them, and Eqs.~\eqref{eq:one}, \eqref{eq:I0} and \eqref{eq:IR} therefore limit both the width of the band and the level held in it}. Let the total reflection be held below one over a band of width $\Delta\omega$, and let $\Gamma_B<1$ be the largest value of $\sqrt{R}$ in that band. The band then contributes at least $\Delta\omega\ln(1/\Gamma_B)$ to $I_R$. Outside the band the integrand $\frac12\ln(1/R)$ is positive where $R<1$ and negative where $R>1$. With the integrated gain $I_{\rm gain}=\frac12\int_{R>1}\ln R\dd\omega$, Eq.~\eqref{eq:IR} gives
\begin{equation}
 \Delta\omega\,\ln\frac{1}{\Gamma_B}\le\frac{\pi\min(Y_0,G_L)}{C_{\rm eff}}+I_{\rm gain} ,
 \label{eq:band}
\end{equation}
and in the same way $\Delta\omega\ln(1/\gamma_B)\le I_0+I_{{\rm gain},0}$ for the level $\gamma_B$ of the carrier, where $I_{{\rm gain},0}=\int_{|\gamma_0|>1}\ln|\gamma_0|\dd\omega\le I_{\rm gain}$ is the gain of the carrier alone. For absolutely continuous modulation, a sufficient condition for $R\le1$ at all frequencies is $\dot C_L\ge-2G_L$ almost everywhere (see Fig.~\ref{fig:circuit}(c) and Appendix~B). Gain does not imply an instability. As mentioned before, the one-state load is always stable, yet a deep and fast (i.e., large $\dot{C}_L$) modulation can make it return more power than it receives.

The total reflection also governs a pulse whose arrival is not timed to the pump. Averaged over the arrival time within one period, the interference between sidebands that come from different incident frequencies vanishes, and the mean reflected energy is the incident energy spectrum weighted by $R(\omega)$~\cite[Sec.~S3]{sm}. The total-reflection integral bound is therefore the relevant spectral constraint for such a pulse, rather than the carrier bound. A particular arrival time can do better; that advantage belongs to the synchronization of Refs.~\cite{sh18,yang,olguin}, and not to the periodic modulation alone.

\begin{figure}[t]
\centering\includegraphics[width=\columnwidth]{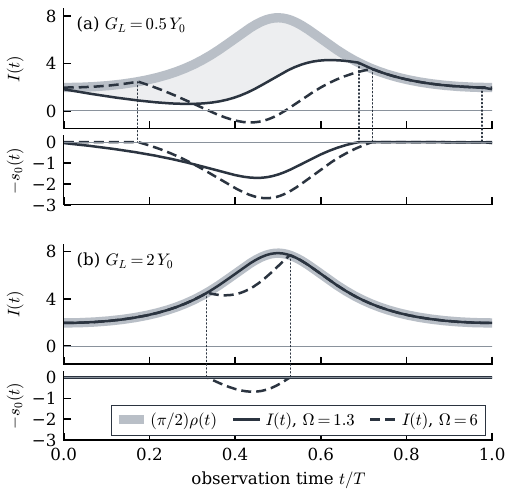}
\caption{The integral at a fixed observation time over one period, for $C_L(t)=C_0[1+0.6\cos\Omega t]$ with $\Omega=1.3$ (full line) and $\Omega=6$ (dashed), in units of $Y_0/C_0$. The wide gray line is the ceiling $(\pi/2)\rho(t)$ of Eq.~\eqref{eq:one}. The strip below each panel shows the zero of $\Gamma(\omega;t)$ on the imaginary axis, at $\omega=-js_0(t)$; the dotted lines mark the instants at which it leaves or reaches the real axis, where $I(t)$ has a corner. The shaded gap, drawn for $\Omega=1.3$, is $\pi$ times its depth. (a) $G_L=0.5Y_0$ (upper two panels). (b) $G_L=2Y_0$ (lower two panels); for $\Omega=1.3$ there is no zero at any time and $I(t)$ lies on the ceiling.}
\label{fig:fixed}
\end{figure}

\begin{figure}[t]
\centering\includegraphics[width=\columnwidth]{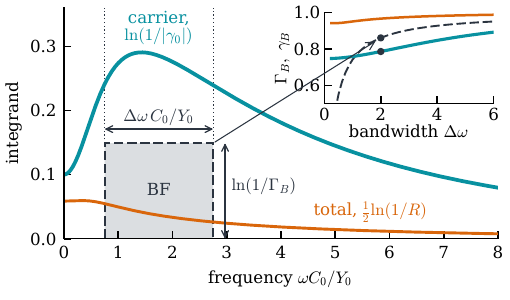}
\caption{The integrands of Eq.~\eqref{eq:ints} for $C_L(t)=C_0[1+0.85\cos\Omega t]$ with $G_L=0.05Y_0$ and $\Omega=0.25$, in units of $Y_0/C_0$. Rectangle: the BF bound of the static load $C_{\rm eff}$ for the band between the dotted lines. Inset: the lowest level that this load holds over a band of width $\Delta\omega$, for the carrier (lower full line) and for the total (upper full line), against the BF bound (dashed); dots: $\Delta\omega=2$.}
\label{fig:ints}
\end{figure}

\emph{Examples.}---{First we demonstrate the temporal bound of Eq.~(\ref{eq:one}) for the harmonic modulation $C_L(t)=C_0[1+m\cos\Omega t]$, for which $C_{\rm eff}=C_0\sqrt{1-m^2}$; frequencies and integrals are given in units of $Y_0/C_0$.}
{Figure~\ref{fig:fixed} shows Eq.~\eqref{eq:one} for $m=0.6$, two pump frequencies, $\Omega=1.3$ and $\Omega=6$, and two conductances on either side of the line admittance: $G_L=0.5Y_0$, for which the unmodulated load has a zero and its integral lies below the ceiling, and $G_L=2Y_0$, for which it has none and its integral is on the ceiling.} The upper two panels are for $G_L=0.5Y_0$: the first shows the integral $I(t)$ under its ceiling, and the second the depth $s_0(t)$ of the zero of $\Gamma(\omega;t)$. A zero is present most of the time, and with the faster pump the integral even turns negative during part of the period; at those instants $|\Gamma(\omega;t)|$ exceeds one over a wide range of frequencies. The lower two panels show the same for $G_L=2Y_0$. With the slower pump $\Gamma(\omega;t)$ never has a zero, so $I(t)= (\pi/2)\rho(t) = \pi Y_0/C_L(t)$ throughout the period; with the faster pump a zero appears during a fifth of the period.

Figure~\ref{fig:ints} compares the modulated load with the static load $C_{\rm eff}$ over a band, for $G_L=0.05Y_0$ and a deep, slow modulation, $m=0.85$ and $\Omega=0.25$, so that $C_{\rm eff}=0.527C_0$. The rectangle is the best that any lossless network can do for the static load $C_{\rm eff}$ over a band of width $\Delta\omega=2$: by the BF bound its area is $\pi G_L/C_{\rm eff}=0.298$, so the reflection cannot be held below $\Gamma_B=0.862$. The carrier of the modulated load lies above the rectangle throughout the band, that is, $|\gamma_0|<0.787$, and its area in the band alone, $0.544$, exceeds the whole rectangle.  {The integrand of the total, by contrast, stays below the top of the rectangle, with $\sqrt{R}>0.947$ in the band: nearly all the incident power is reflected, since the power that leaves the carrier returns in the sidebands, so the load remains far from matched}. The inset repeats the comparison for other bandwidths: the carrier is below the BF bound only for bands wider than about $1.1$. For this example a slow pump enables the carrier to remain below the BF bound; for $\Omega$ large against $\Omega_c=\pi(Y_0+G_L)\av{|1/C_L-1/C_{\rm eff}|}$ the carrier approaches the reflection of the static load $C_{\rm eff}$~\cite[Sec.~S3]{sm}. The design is an example and not an optimum.

{Finally}, to illustrate how these bounds constrain the temporal degrees
of freedom, we evaluated Eq.~\eqref{eq:IR} for 5000 randomly
generated loads, spanning three decades of load conductance
and modulation frequency and including harmonic, multiharmonic,
switched, and sawtooth waveforms (see Ref.~\cite[Sec.~S4]{sm} for numerical details).
Figures~\ref{fig:circuit}(d) and \ref{fig:circuit}(e) show{,
for the samples with $G_L\le2Y_0$,}
that the static load with capacitance $C_{\rm eff}$ separates
the carrier and total reflection integrals: the former lies
on or above the static curve, and the latter on or below it,
even in the presence of parametric gain.
For $G_L\ge Y_0$, {\emph{all}} carrier integrals attain the ceiling,
irrespective of the modulation waveform and frequency.
For $G_L<Y_0$, they lie between the static curve and the
ceiling, {within the limit of Eq.~\eqref{eq:depth_bound},} their position being dictated by the depth  {$ s_g$ of the
carrier zero, Eq.~\eqref{eq:I0}}.

\emph{Discussion and Conclusions.}---We have established 
fundamental bounds over the temporal degrees of freedom 
of time-modulated loads. The single BF integral is 
replaced by three distinct integrals, governing reflection 
at a fixed observation time, at the carrier, and across 
all sidebands. Despite the infinite-dimensional space of 
modulation waveforms, the universal period-averaged bounds 
depend only on the harmonic mean of the modulated reactive 
element, while its minimum value further constrains the 
carrier enhancement.

{For the loads considered here, the carrier and the total-reflection integrals, which coincide for a static load, are separated under modulation by the integral of the static load $C_{\rm eff}$: the total-reflection integral cannot exceed it, while for $G_L<Y_0$ the carrier integral always does, because the power that leaves the carrier returns in the sidebands. In the example of Fig.~\ref{fig:ints}, a slow pump thereby holds the carrier below the BF bound of the static load $C_{\rm eff}$ over a band, while the total reflection stays close to one. More broadly, our results illustrate that revoking the assumptions underlying classical performance bounds does not eliminate fundamental limitations, but rather reveals new bounds governing the additional degrees of freedom.}

\emph{Data availability.}---The data and scripts that support the findings are available from the authors upon reasonable request.

\begin{center}\textbf{End Matter}\end{center}
\setcounter{equation}{0}
\renewcommand{\theequation}{A\arabic{equation}}
\renewcommand{\theHequation}{A\arabic{equation}}

\emph{Appendix A: Determinant bound.}---The bound on $I_R$ in Eq.~\eqref{eq:IR} follows in three steps.

(i) \emph{The reflection operator.} For an incident wave $a=p(t)e^{j\omega t}$ with a periodic envelope $p$, write the charge as $q=2\sqrt{Y_0}\,\xi(t)e^{j\omega t}$. Equation~\eqref{eq:ss} then reads $L\xi=p$, and the reflected envelope is $-p+\rho\,\xi=Sp$, with
\begin{equation}
\begin{aligned}
 S&=-L_zL^{-1},\qquad L=\partial_t+j\omega+\lambda(t),\\
 L_z&=L-\rho=\partial_t+j\omega-A_z(t),\mbox{ }A_z=\frac{Y_0-G_L}{C_L(t)} .
\end{aligned}
\label{eq:AS}
\end{equation}
Here $L$ describes the load on the line, and $L_z$ the load when the reflected wave vanishes. In the basis of the harmonics $e^{jk\Omega t}$, $[S]_{nk}=\gamma_{n-k}(\omega+k\Omega)$.

(ii) \emph{The determinant.} Let $\det S$ be the limit of the determinants of the sections that keep the harmonics $|n|\le N$. The Hill-type formula of Denk~\cite{denk} and the multiplicativity of Hu and Wang~\cite{huwang} give, with the mean decay rate $\sigma=\av{\lambda}=(Y_0+G_L)/C_{\rm eff}$,
\begin{equation}
 |\det S|=e^{-\av{\rho}T/2}\,\frac{\big|e^{j\omega T}-e^{\av{A_z}T}\big|}{\big|e^{j\omega T}-e^{-\sigma T}\big|} ,
 \label{eq:Amod}
\end{equation}
for every bounded modulation, switched waveforms included. The modulation enters only through its means.

(iii) \emph{The bound.} By Hadamard's inequality, $\sum_k\frac12\ln R(\omega+k\Omega)\ge\ln|\det S|$. Integrated over one zone, $0<\omega<\Omega$, the left side is $-2I_R$. On the right, by Jensen's formula, the mean of $\ln|e^{j\varphi}-z|$ over the unit circle is $\ln\max(1,|z|)$, so that only the numerator of Eq.~\eqref{eq:Amod} contributes, and only if $\av{A_z}>0$, that is if $G_L<Y_0$. Hence
\begin{equation}
I_R\le\pi\Big[\frac{\av{\rho}}{2}-{\max(\av{A_z},0)}\Big]=\frac{\pi\min(Y_0,G_L)}{C_{\rm eff}} .
 \label{eq:Abound}
\end{equation}
The load with $b=0$ grows only if $G_L<Y_0$, and it then removes exactly $\pi(Y_0-G_L)/C_{\rm eff}$ from the ceiling $\pi Y_0/C_{\rm eff}$. Steps (ii) and (iii) are completed in Ref.~\cite[Sec.~S2]{sm}.

\setcounter{equation}{0}
\renewcommand{\theequation}{B\arabic{equation}}
\renewcommand{\theHequation}{B\arabic{equation}}
\begin{figure}[t]
\centering\includegraphics[width=\columnwidth]{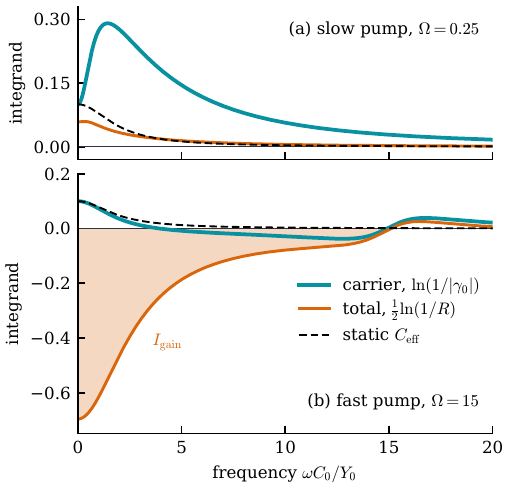}
\caption{The integrands of Eq.~\eqref{eq:ints} for $C_L(t)=C_0[1+0.85\cos\Omega t]$ and $G_L=0.05Y_0$, in units of $Y_0/C_0$, with the static load $C_{\rm eff}$ on the same line (dashed). (a) Slow pump, $\Omega=0.25$, as in Fig.~\ref{fig:ints}. (b) Fast pump, $\Omega=15$; the shaded area below the axis is the part of the integrated gain $I_{\rm gain}$ in the range shown.}
\label{fig:gain}
\end{figure}

\emph{Appendix B: Gain without instability.}---The loads of Fig.~\ref{fig:circuit} have no instability, and they can nevertheless return more power than they receive. The two statements concern different things. Stability is a property of the free response: with no incident wave the charge of the parallel load obeys $\dot q=-\lambda(t)q$ with $\lambda>0$, and it decays monotonically whatever the modulation. Gain is a property of the driven steady state, in which the modulated capacitor exchanges energy with the pump. For real signals and absolutely continuous modulation, the power that the parallel load takes from the line is
\begin{equation}
 a^2-b^2=\Big(G_L+\frac{\dot C_L}{2}\Big)v^2+\frac{\mathrm d}{\mathrm dt}\Big(\frac12C_Lv^2\Big) .
 \label{eq:Bpower}
\end{equation}
The second term is the rate of change of the stored energy, and its long-time mean vanishes in the bounded steady state. The first term is the power dissipated in $G_L$ plus the power $\dot C_Lv^2/2$ that the capacitor delivers to the pump. While $\dot C_L<-2G_L$ it is negative: the pump then feeds the line through the capacitor faster than the conductance dissipates. If its long-time mean is negative, the reflected power exceeds the incident power and $R(\omega)>1$. For absolutely continuous modulation, the condition $\dot C_L\ge-2G_L$ almost everywhere, or $\dot L_L\ge-2R_L$ for the series load, therefore excludes gain. Note that this is a sufficient and not a necessary condition. In the steady-state power balance Eq.~\eqref{eq:Bpower} also gives the power that the pump supplies: per unit incident power it is $R+T_E-1$, where $T_E$ is the power dissipated in $G_L$ at all the lines together.

In the integrals, gain appears as a negative integrand. Where $R>1$ the integrand $\frac12\ln(1/R)$ of $I_R$ is below zero, and the area that it encloses below the axis is the integrated gain $I_{\rm gain}$ of Eq.~\eqref{eq:band}. Figure~\ref{fig:gain} shows the two cases for the waveform of Fig.~\ref{fig:ints}. With the slow pump, $\Omega=0.25$, both integrands are positive at all frequencies, although $\dot C_L\ge-2G_L$ does not hold during part of the period. With the fast pump, $\Omega=15$, the integrand of the total is negative from zero frequency up to about the pump frequency. It reaches $-0.70$ at $\omega=0$, where $\sqrt{R}=2.0$, and the shaded area is $2.97$. Two narrower ranges of weak gain at higher frequencies, outside the figure, raise the integrated gain to $I_{\rm gain}=3.00$. The carrier shares a small part of this gain: its integrand is slightly negative between $\omega\approx4$ and $\omega\approx15$, where $|\gamma_0|$ reaches $1.04$, and the gain of the carrier alone is $I_{{\rm gain},0}=0.25$. At low frequency it follows the static load $C_{\rm eff}$, as it must for a fast pump~\cite[Sec.~S3]{sm}. The load is stable in both cases.
\end{document}